\documentclass[
    aps,
    pre,
    reprint,
    superscriptaddress,
    amsmath,
    amssymb,
    longbibliography,
    floatfix,
    showkeys
]{revtex4-2}

\usepackage{graphicx}
\usepackage{amsfonts}
\usepackage{bm}
\usepackage[hidelinks]{hyperref}

\begin{document}

\title{Nonadditive-entropy regularization of the generalized Grüneisen response at quantum criticality in XY spin chains}

\author{Lorenzo Naselli}
\email{lorenzo.naselli04@gmail.com}
\affiliation{Dipartimento di Fisica e Astronomia ``Ettore Majorana'', Universit\`a degli Studi di Catania, Via S. Sofia 64, 95125 Catania, Italy}
\affiliation{Scuola Superiore di Catania, Universit\`a degli Studi di Catania, Via Valdisavoia 9, 95123 Catania, Italy}

\author{Alessandro Pluchino}
\email{alessandro.pluchino@ct.infn.it}
\thanks{These authors contributed equally to this work.}
\affiliation{Dipartimento di Fisica e Astronomia ``Ettore Majorana'', Universit\`a degli Studi di Catania, Via S. Sofia 64, 95125 Catania, Italy}
\affiliation{INFN Sezione di Catania, 95123 Catania, Italy}

\author{Andrea Rapisarda}
\email{andrea.rapisarda@ct.infn.it}
\thanks{These authors contributed equally to this work.}
\affiliation{Dipartimento di Fisica e Astronomia ``Ettore Majorana'', Universit\`a degli Studi di Catania, Via S. Sofia 64, 95125 Catania, Italy}
\affiliation{INFN Sezione di Catania, 95123 Catania, Italy}
\affiliation{Complexity Science Hub Vienna, Metternichgasse 8, 1030 Vienna, Austria}

\author{Filippo Caruso}
\email{filippo.caruso@unifi.it}
\thanks{These authors contributed equally to this work.}
\affiliation{Physics and Astronomy Department, Florence University, via Sansone 1, Sesto Fiorentino, Italy}

\author{Constantino Tsallis}
\email{tsallis@cbpf.br}
\thanks{These authors contributed equally to this work.}
\affiliation{Dipartimento di Fisica e Astronomia ``Ettore Majorana'', Universit\`a degli Studi di Catania, Via S. Sofia 64, 95125 Catania, Italy}
\affiliation{Complexity Science Hub Vienna, Metternichgasse 8, 1030 Vienna, Austria}
\affiliation{Centro Brasileiro de Pesquisas F\'isicas, Rua Xavier Sigaud 150, Rio de Janeiro 22290-180, Brazil}
\affiliation{Santa Fe Institute, 1399 Hyde Park Road, Santa Fe, NM 87501, USA}

\begin{abstract}
Within Boltzmann--Gibbs statistical mechanics, thermodynamic response functions
such as the susceptibility and the Gr\"uneisen parameter diverge at continuous phase
transitions in the thermodynamic limit. Although mathematically consistent, these
divergences cannot be observed directly and pose interpretive challenges,
particularly at quantum critical points. Here we investigate the quantum critical
behavior of a generalized Gr\"uneisen parameter for one-dimensional quantum spin
chains within a nonadditive statistical framework based on the entropy $S_q$.
Building on recent results for the transverse-field Ising model, we extend the
analysis to the anisotropic XY chain in a transverse magnetic field. We show that
the generalized Gr\"uneisen parameter remains finite at the quantum critical point
for the value $q=q^{\ast}$ of the entropic index that restores thermodynamic
extensivity. As the anisotropy $\gamma$ decreases from $1$ (the Ising limit) toward
$0$ (the XX limit), a power-law behavior emerges, indicating a crossover between
the two universality classes.
\end{abstract}

\keywords{Quantum phase transitions, quantum criticality, Tsallis entropy, nonadditive statistical mechanics, generalized Gr\"uneisen parameter, XY spin chain, thermodynamic extensivity, entanglement}

\maketitle

\section{Introduction}\label{sec1}

The theory of critical phenomena is among the major achievements of statistical physics. Within the Boltzmann--Gibbs (BG) framework, continuous phase transitions are characterized by divergences in quantities such as the susceptibility, specific heat, correlation length, and Gr\"uneisen parameter in the thermodynamic limit. While this description captures critical scaling, finite experimental resolution limits direct access to the singular point.

The issue is particularly relevant to quantum phase transitions \cite{sachdev2023quantum}, where criticality emerges at zero temperature from competition between noncommuting terms in the Hamiltonian. One-dimensional quantum spin chains, comprising localized spins with short-range exchange interactions in a transverse magnetic field, provide widely studied examples \cite{Osterloh2002,Vidal2003,Its2005,Latorre2004,Osborne_2002}.

For subsystems of such chains, the von Neumann entropy follows an area law in gapped phases and grows logarithmically with block length at one-dimensional critical points \cite{Vidal2003,Latorre2004,Pasquale_Calabrese_2004}. In neither case is its block-size dependence extensive.

A possible resolution has been proposed within generalized statistical mechanics based on the nonadditive entropy $S_q$ \cite{Tsallis1988}. For a special value of the entropic index $q=q^{\ast}$, determined by the central charge of the underlying conformal field theory, the critical block entropy becomes extensive \cite{caruso2008nonadditiveentropyreconcilesarea}. Remarkably, this same value has also been proposed to render certain critical response functions finite.

The two uses of $q^{\ast}$ probe different aspects of the ground state. The extensivity condition concerns the entropy of a block whose length grows without bound, whereas the generalized response studied here is calculated from the reduced state of a single spin. Establishing a connection between these scales is therefore part of the physical question addressed by the paper.

Recent work has reported this mechanism for the transverse-field Ising model: a Gr\"uneisen-like response constructed from $S_q$ remains finite at $q=q^{\ast}$ \cite{Soares2025}. The Gr\"uneisen parameter has also been described as an \textit{entanglement compass} for quantum criticality \cite{Squillante_2023}. These findings motivate a test of whether the proposed nonadditive regularization extends beyond the Ising model.

An important question remains: to what extent does this nonadditive regularization extend beyond the Ising limit? In particular, does the generalized Gr\"uneisen parameter remain finite in the anisotropic XY chain, whose isotropic limit has a different universality class and richer critical behavior?

For every nonzero anisotropy, the XY transition at $\lambda=1$ belongs to the Ising universality class, so the block-extensivity prescription selects the same $q^{\ast}$. The isotropic XX chain is qualitatively different: its zero-field, half-filled state is gapless and has central charge $c=1$. Varying the anisotropy thus tests the proposed response within the Ising class while also exposing its crossover toward the XX regime.

We address this question by extending the nonadditive analysis to the one-dimensional XY model in a transverse field. Using its exact thermodynamic-limit solution, we compute the generalized entropy and its derivative near the critical point. The index $q=q^{\ast}$ is determined by the central charge $c$, which governs the scaling of critical block entanglement \cite{Pasquale_Calabrese_2004}. We find a finite generalized Gr\"uneisen response at this index throughout the anisotropic Ising regime. As $\gamma$ approaches zero, the response exhibits a power-law increase, signaling a crossover toward the XX regime. These results support the extension of the proposed regularization mechanism beyond the Ising chain.

Our results provide further evidence that nonadditive statistical mechanics offers a useful extension of the theory of critical phenomena. They also support the role of $q^{\ast}$ as a classifier of quantum critical behavior across spin models, sensitive to the universality class but insensitive to microscopic details within the class. In the present work, the interactions are short ranged; extending this conclusion to broader interaction classes requires separate analysis.

\section{Models and Methods}

\subsection{Quantum spin chains and criticality}

We consider one--dimensional quantum spin-$1/2$ chains subjected to a transverse magnetic field, which constitute paradigmatic models for the study of quantum phase transitions at zero temperature. In particular, we focus on the Transverse-Field Ising Model (TFIM) as a reference case and on its natural generalization, the anisotropic XY model.

The Hamiltonian of the one-dimensional transverse-field Ising model  is given by
\begin{equation}
\hat{H}_{\mathrm{Ising}} = -J \sum_{j=1}^{N} \hat{\sigma}^z_j \hat{\sigma}^z_{j+1}
-  B \sum_{j=1}^{N} \hat{\sigma}^x_j ,
\end{equation}
where $\hat{\sigma}^{x,z}_j$ are Pauli operators acting on site $j$, $J$ is the exchange coupling, and $B$ is the transverse-field strength. We define the dimensionless coupling-to-field ratio $\lambda=J/B$. In the thermodynamic limit, the transition occurs at $\lambda_c=1$.
Note that the chosen boundary condition, open or periodic, is irrelevant in the thermodynamic limit.

In units of $B$, the anisotropic XY model is described by
\begin{equation}
\hat{H}_{\mathrm{XY}} = -\lambda\sum_{j=1}^{N}\left(\frac{1+\gamma}{2}\hat\sigma^z_j\hat\sigma^z_{j+1}+\frac{1-\gamma}{2}\hat\sigma^y_j\hat\sigma^y_{j+1}\right)-\sum_{j=1}^{N}\hat\sigma^x_j, 
\label{XY Hamilt.}
\end{equation}
where $\gamma$ is the anisotropy parameter. At $\gamma=1$, Eq.~(\ref{XY Hamilt.}) reduces to the Ising chain; $\gamma=-1$ gives a unitarily equivalent chain with the ordering axis rotated.
The model is exactly solvable through Jordan--Wigner and Bogoliubov transformations \cite{lieb1961two, barouch1971statistical,Osborne_2002}. For $\gamma\neq0$, the transition at $\lambda_c=1$ belongs to the Ising universality class, with central charge $c=1/2$. In the isotropic limit $\gamma=0$, the Hamiltonian becomes the XX model. Its half-filled, zero-field point $B=0$ (or $\lambda\to\infty$) lies within a gapless phase described by a free-boson conformal field theory with $c=1$. Since Eq.~(\ref{XY Hamilt.}) is normalized by $B$, this limit must be expressed in units of $J$. The change in central charge provides a test of the proposed regularization across universality classes.

The Hamiltonians at $\gamma$ and $-\gamma$ are related by a rotation exchanging the $y$ and $z$ axes; they therefore have equivalent critical behavior. We focus on $\gamma\geq0$ without loss of generality. The Hamiltonian is also invariant under a global rotation by $\pi$ about the $x$ axis, represented by
\begin{equation}
\hat{U}_{\mathbb{Z}_2} = e^{i \frac{\pi}{2} \sum_j \hat{\sigma}_j^x} = i^N \prod_{j=1}^N \hat{\sigma}^x_j \label{U_z2}
\end{equation}
Since $\hat\sigma_j^x\hat\sigma_j^z\hat\sigma_j^x=-\hat\sigma_j^z$, this transformation reverses the $z$ component of every spin while leaving the Hamiltonian unchanged. For $0<\gamma\leq1$, the symmetry is spontaneously broken in the ordered phase $\lambda>1$, where the longitudinal magnetization $M_z=\langle\hat\sigma^z\rangle$ can acquire a finite value. In the disordered phase $\lambda<1$, $M_z$ vanishes. The transverse magnetization along the field is $M_x=\langle\hat\sigma^x\rangle$. For $\gamma=0$, the symmetry is enlarged to a continuous $U(1)$ symmetry in the $yz$ plane, yielding different critical behavior.

\subsection{Nonadditive entropy and extensivity criterion}

Entanglement near quantum phase transitions has been studied extensively, establishing a connection between condensed-matter physics and quantum information theory \cite{amico2008entanglement,Osterloh2002,Vidal2003,Its2005,Latorre2004}. In the one-dimensional transverse-field Ising model, Osborne and Nielsen \cite{Osborne_2002} showed that local entanglement measures exhibit strong signatures of criticality. The nearest-neighbor concurrence develops a peak near the transition, while its field derivative diverges logarithmically. The single-site von Neumann entropy remains continuous but is nonanalytic at criticality, where its field derivative is also singular \cite{Osborne_2002}.

At the scale of a block of $L$ contiguous spins, ground-state entanglement saturates in gapped regimes, whereas at criticality the von Neumann entropy grows logarithmically with $L$ \cite{calabrese2005evolution,Latorre2004,Pasquale_Calabrese_2004}. This subextensive growth motivates an alternative entropy-based description of strongly correlated, scale-invariant states \cite{caruso2008nonadditiveentropyreconcilesarea,Tsallis1988,TsallisChaos2025,Saguia_2010,PhysRevA.75.052329}.

To account for the anomalous scaling of critical block entanglement, we use the $q$-generalized framework based on the nonadditive entropy $S_q$ \cite{Tsallis1988}. For a density matrix $\hat\rho$, this entropy is defined as
\begin{equation}
S_q(\hat{\rho}) = k \frac{1 - \mathrm{Tr}\,\hat{\rho}^q}{q-1}, \label{S_q general}
\end{equation}
where $k$ fixes the entropy units. It reduces to the von Neumann entropy as $q\to1$. We use block reduced density matrices to determine $q^{\ast}$ and a single-site reduced density matrix for the generalized Gr\"uneisen analysis.

There exists a unique entropic index $q^*$ that fully restores the extensivity of the measure, ensuring $S_q(\hat{\rho}_L) \propto L$ \cite{caruso2008nonadditiveentropyreconcilesarea}. Crucially, this optimal value $q^*$ is not arbitrary; within the CFT scaling assumptions used in \cite{caruso2008nonadditiveentropyreconcilesarea}, the extensivity-restoring index is determined by the central charge of the underlying quantum spin chain:
\begin{equation}
q^{\ast} = \frac{\sqrt{9 + c^2} - 3}{c} \;\;\;(c>0)\,.
\label{canonical}
\end{equation}
For the Ising universality class ($c = 1/2$), one finds $q^{\ast} = \sqrt{37}-6 \simeq 0.0828$, while for the XX model ($c = 1$) the corresponding value is $q^{\ast} = \sqrt{10}-3 \simeq 0.1623$ 
and the BG value $q^{\ast}=1$ is recovered as $c\to\infty$. Equation~(\ref{canonical}) applies to the canonical ensemble; for the microcanonical ensemble, the relation $q^{\ast}=1-1/(3c)$ has also been proposed \cite{Tsallis_2026}.

\begin{figure}[htbp]
    \centering
    \includegraphics[width=\linewidth]{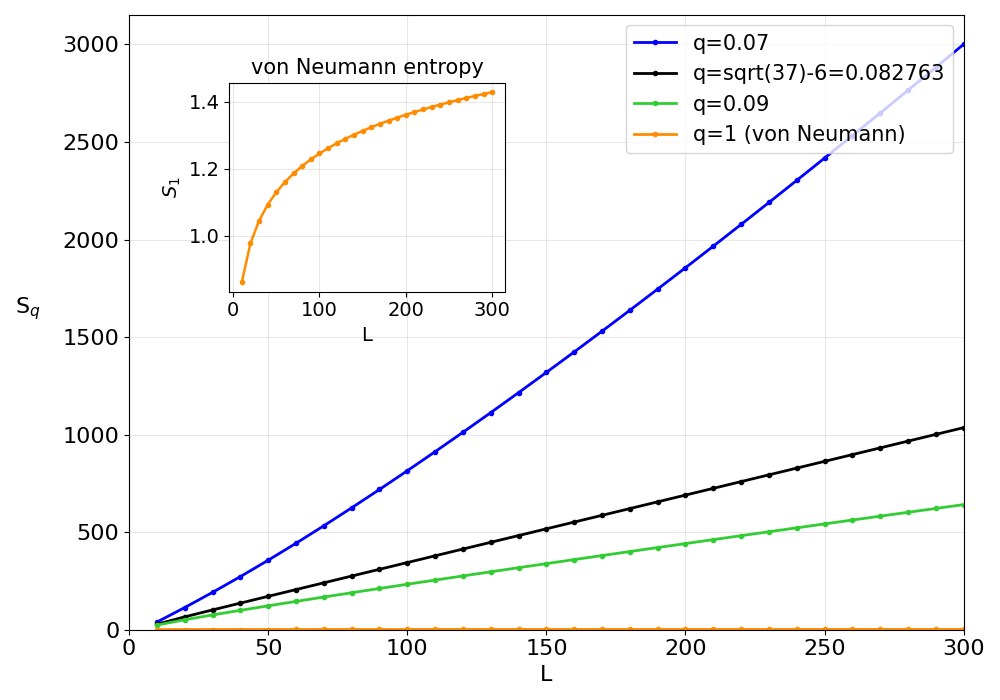}
    \caption{Block entropy $S_q$ versus block length $L$ for the critical Ising chain ($\gamma=1$). The black curve, calculated at $q=q^{\ast}$, grows linearly with $L$, as expected from the extensivity criterion. This plot reproduces the analysis of Ref.~\cite{caruso2008nonadditiveentropyreconcilesarea}. Inset: the von Neumann entropy $S_1(\hat\rho_L)$, showing logarithmic growth proportional to $(c/3)\ln L$.}
    \label{S_q vs L gamma=1}
\end{figure}

\begin{figure}[htbp]
    \centering
    \includegraphics[width=\linewidth]{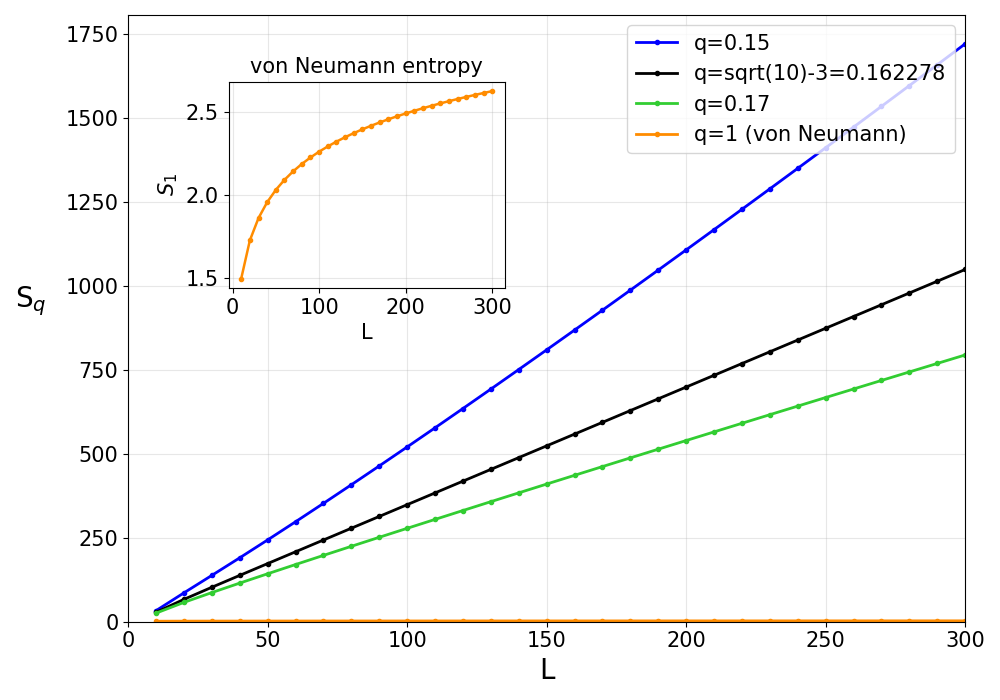}
    \caption{Block entropy $S_q$ versus $L$ for the isotropic XX chain ($\gamma=0$), obtained by the procedure used in Fig.~\ref{S_q vs L gamma=1}. We consider the zero-field, half-filled chain ($B=0$), which lies in the gapless XX phase and has central charge $c=1$. The corresponding index is $q^{\ast}=\sqrt{10}-3\simeq0.1623$. With $\lambda=J/B$, this point is reached as $\lambda\to\infty$.}
    \label{S_q vs L gamma=0}
\end{figure}

Two limits must be distinguished: the chain size $N\to\infty$ and the block size $L\to\infty$, with $1\leq L\leq N$. Let $\hat\rho_N$ be the density matrix of a pure ground state of the full chain. The reduced density matrix of an $L$-spin block is $\hat\rho_L(L,N)=\operatorname{Tr}_{N-L}\hat\rho_N$ \cite{latorre2004groundstateentanglementquantum}; its entropy $S_q(L,N)$ follows from Eq.~(\ref{S_q general}). The single-site state corresponds to $L=1$, while the full-chain state corresponds to $L=N$. Because the latter is pure, $S_q(N,N)=0$. By contrast, a reduced block state is generally mixed because of its entanglement with the rest of the chain, so $S_q(L,N)$ is nonzero.

For fixed $N$, the Schmidt decomposition implies $S_q(L,N)=S_q(N-L,N)$ for complementary blocks \cite{Soaresetal2026}. In the chains considered here, the block entropy increases as $L$ approaches $N/2$ and then decreases symmetrically; see Fig.~3 of Ref.~\cite{Soaresetal2026}. We first take $N\to\infty$ and then study the growth with $L$. For $q>q^{\ast}$, this growth is sublinear, whereas for $q<q^{\ast}$ it is superlinear. Only at $q=q^{\ast}$ does it become asymptotically linear: $\lim_{L\to\infty}S_{q^{\ast}}(L,\infty)/L$ is finite and nonzero. We use this extensivity criterion to select the entropic index for the subsequent analysis of the critical response.

The order of limits matters for interpreting the figures. At fixed $N$, the entropy must return to zero when the block becomes the whole pure chain. As $N$ grows, this descending branch moves to larger $L$; after taking the infinite-chain limit, the block entropy can be studied over arbitrarily large lengths. The linear large-$L$ behavior at $q^{\ast}$ is the feature used here, rather than the entropy of any particular finite block.

\subsection{Generalized Gr\"uneisen parameter}

The Gr\"uneisen parameter is an important probe of critical behavior. At finite temperature, it is defined as the ratio of the thermal expansion coefficient to the specific heat.

At zero temperature, quantum phase transitions are driven by quantum fluctuations and changes in ground-state correlations. In this context, an entanglement-based analogue of the Gr\"uneisen parameter has been described as an \textit{entanglement compass} \cite{Squillante_2023}. It probes the variation of an entanglement-related quantity, such as the von Neumann entropy or concurrence, with a nonthermal tuning parameter $\lambda$. A singular response can therefore locate the critical point and reveal how thermodynamic behavior is related to the scaling of quantum correlations \cite{Soares2025}.

Following Ref.~\cite{Soares2025}, we write the zero-temperature entropy-based response, up to a proportionality factor, as
\begin{equation}
\Gamma_{0K} \propto \left( \frac{\partial S}{\partial \lambda} \right)
\end{equation}
Within the Boltzmann--Gibbs framework, this quantity diverges at the quantum critical point in the thermodynamic limit.

We generalize this definition by replacing the von Neumann entropy with $S_q$, yielding the $q$-generalized response associated with the zero-temperature Grüneisen construction.
\begin{equation}
\Gamma_{0K}^{(q)} \propto \left( \frac{\partial S_q}{\partial \lambda} \right)
\end{equation}
This formulation allows us to investigate how the critical behavior depends on $q$, and in particular whether the response remains finite at $q=q^{\ast}$ as the anisotropy $\gamma$ is varied.

The construction links two steps of the analysis. We first select $q^{\ast}$ independently from the scaling of a large block, using Eq.~(\ref{canonical}). We then use that value in the entropy of a single spin and examine its derivative as $\lambda$ crosses the critical point. This procedure tests whether an index fixed by macroscopic extensivity also controls a local critical response.

\section{Results}

\subsection{Exact analytical framework in the thermodynamic limit}

The exact solvability of the one-dimensional anisotropic XY model through Jordan--Wigner and Bogoliubov transformations allows us to evaluate single-site observables directly in the thermodynamic limit ($N\to\infty$), without extrapolating from finite chains.

The nonadditive analysis requires the reduced density matrix $\hat\rho_1$ of a single spin in the infinite chain. For the translation-invariant state that preserves the $\mathbb Z_2$ symmetry, this matrix is diagonal in the $x$ basis and determined by the transverse magnetization $M_x=\langle\hat\sigma^x\rangle$ \cite{Osborne_2002}:
\begin{equation}
\hat\rho_1=\frac{\mathbb I+M_x\hat\sigma^x}{2}.\label{rho_1}
\end{equation}

For the Hamiltonian in Eq.~(\ref{XY Hamilt.}), the magnetization at temperature $T$ is
\begin{equation}
M_x=\frac{1}{\pi}\int_0^\pi d\phi\,
\frac{1+\lambda\cos\phi}{\varepsilon_\phi}
\tanh\!\left(\frac{\beta\omega_\phi}{2}\right),
\label{sigma_x_medio}
\end{equation}
where $\beta=(k_{\mathrm B}T)^{-1}$, $\varepsilon_\phi=\sqrt{(1+\lambda\cos\phi)^2+(\lambda\gamma\sin\phi)^2}$, and $\omega_\phi=2B\varepsilon_\phi$ is the quasiparticle excitation energy. At $T=0$, the hyperbolic tangent tends to unity. The sign follows from the field term in Eq.~(\ref{XY Hamilt.}): at $\lambda=0$, $M_x=1$.

The ground-state transverse susceptibility $\partial M_x/\partial\lambda$ is singular at $\lambda_c=1$. The eigenvalues of $\hat\rho_1$ are $(1\pm M_x)/2$, allowing us to evaluate $S_q$ and $\partial S_q/\partial\lambda$ near the transition. As in Ref.~\cite{Osborne_2002}, the exact thermodynamic-limit expression avoids finite-size effects. The critical behavior of the entropy derivative provides a direct test of the proposed nonadditive regularization.

\subsection{Benchmark: transverse-field Ising chain ($c=1/2$)}

We first benchmark our analytical approach on the transverse-field Ising model ($\gamma=1$).

Combining Eqs.~(\ref{S_q general}), (\ref{rho_1}), and (\ref{sigma_x_medio}), we find that in the BG limit ($q\to1$), $\partial S_q/\partial\lambda$ diverges as $\lambda\to1$. At the extensivity-restoring value $q^{\ast}=\sqrt{37}-6\simeq0.0828$, dictated by $c=1/2$, our numerical results indicate that this singularity is suppressed.

The results therefore indicate that $\Gamma_{0K}^{(q)}\propto\partial S_q/\partial\lambda$ changes from a divergent response for $q>q^{\ast}$ to a vanishing response for $q<q^{\ast}$, with a finite value at $q=q^{\ast}$, in agreement with Refs.~\cite{Soares2025,TsallisChaos2025}.

\begin{figure}[htbp]
\centering
\includegraphics[width=\linewidth]{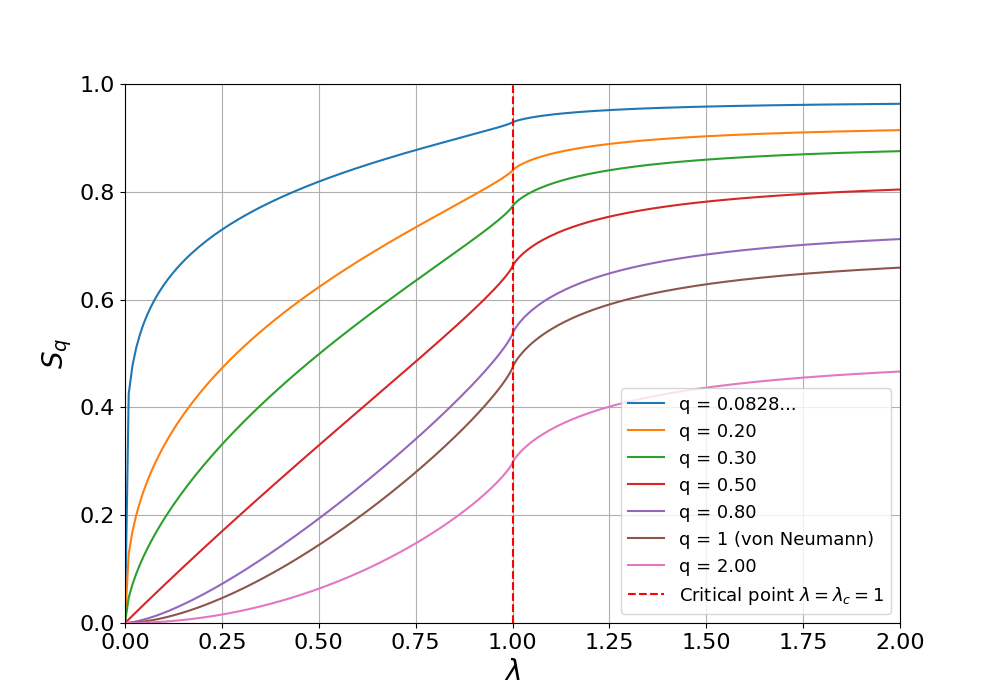}
\caption{Single-site nonadditive entropy $S_q$ versus $\lambda$ for the Ising chain ($\gamma=1$) in the thermodynamic limit. The curves are nonanalytic at $\lambda_c=1$. As $\lambda\to\infty$, the reduced state approaches $\mathbb I/2$, and the entropy approaches its maximally mixed one-site value $S_q(\mathbb I/2)$.}
\label{fig:Ising_Sq}
\end{figure}

\begin{figure}[htbp]
\centering
\includegraphics[width=\linewidth]{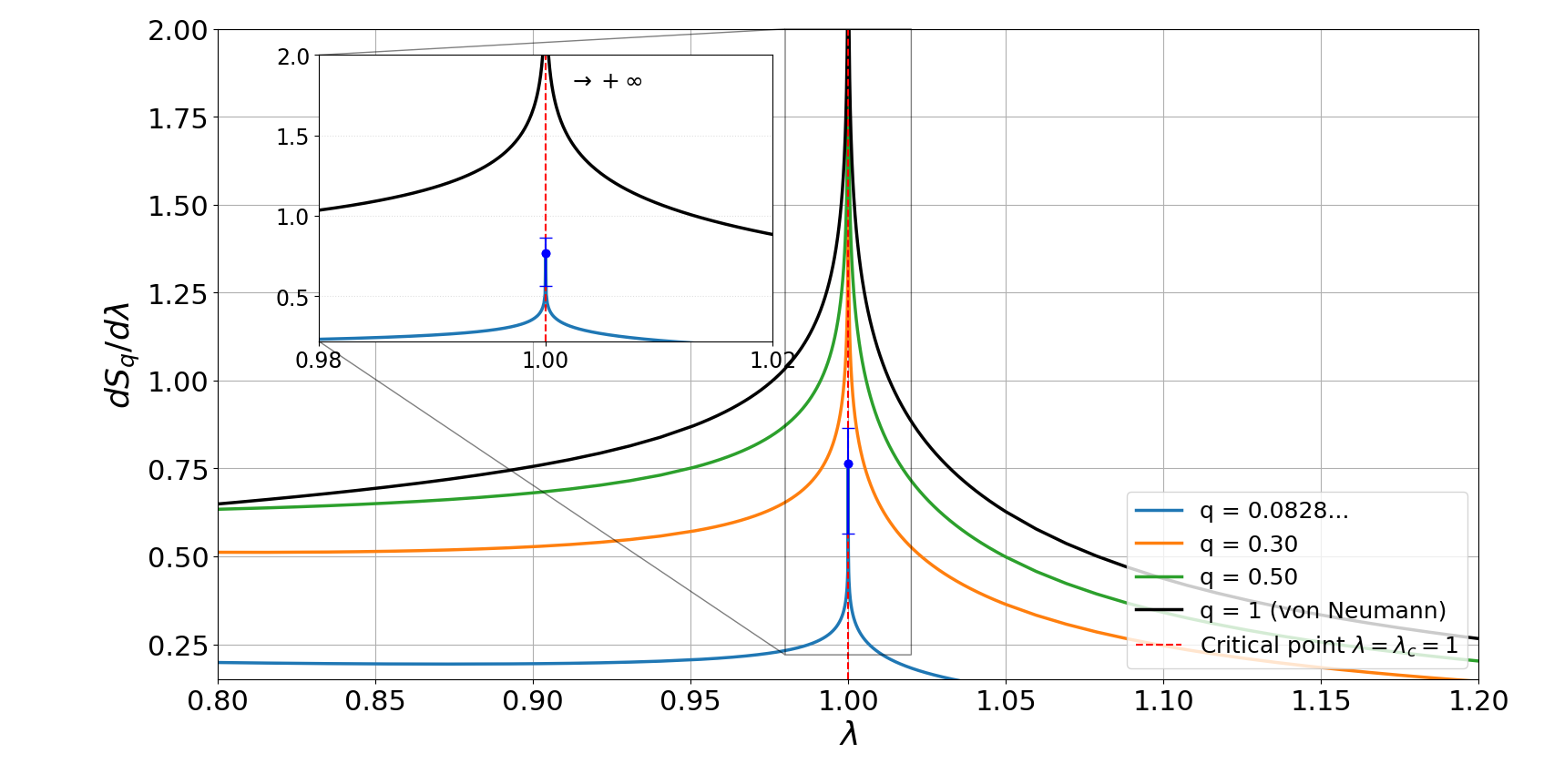}
\caption{Numerical evaluation of $\partial S_q/\partial\lambda$ near $\lambda_c=1$ for the Ising chain. At the plotted resolution, the critical peak is suppressed at $q=q^{\ast}\simeq0.0828$ compared with the BG case $q\to1$ and other values $q>q^{\ast}$. The inset magnifies the critical region. Please note that the $\partial S_q/\partial\lambda$ behavior in the proximity of the critical point was obtained by considering right-hand and left-hand derivatives around $\lambda_c$, within a fixed interval $h = 10^{-10}$. Note that the value of the maximum obtained ($\partial S_q/\partial\lambda \approx 0.756 $), does not include the value reported in \cite{Soaresetal2026}, even considering the error window. This is not a problem; remember that the method used in our analysis is different from the finite exact-diagonalization approach proposed in \cite{Soaresetal2026}. In any case, the convergence values are still comparable.}
\label{fig:Ising_dSq}
\end{figure}

Figure~\ref{fig:Ising_Sq} shows how the single-site entropy varies across the transition for several values of $q$. All curves reflect the change in ground-state correlations at $\lambda_c=1$, while their derivatives respond differently to the chosen index. The comparison in Fig.~\ref{fig:Ising_dSq} makes this index dependence explicit and provides the Ising benchmark for the anisotropy study that follows.

\subsection{Extension to the XY model and crossover behavior}

We now extend the nonadditive analysis across the anisotropic XY chain. We ask whether the regularization found for the Ising model persists for $0<\gamma\leq1$ and how the response changes toward the isotropic limit $\gamma=0$. The zero-field XX chain belongs to a different universality class, governed by a free-boson conformal field theory with $c=1$. The corresponding block-extensivity index is $q^{\ast}=\sqrt{10}-3\simeq0.1623$.

\begin{figure}[htbp]
\centering
\includegraphics[width=1.0\linewidth]{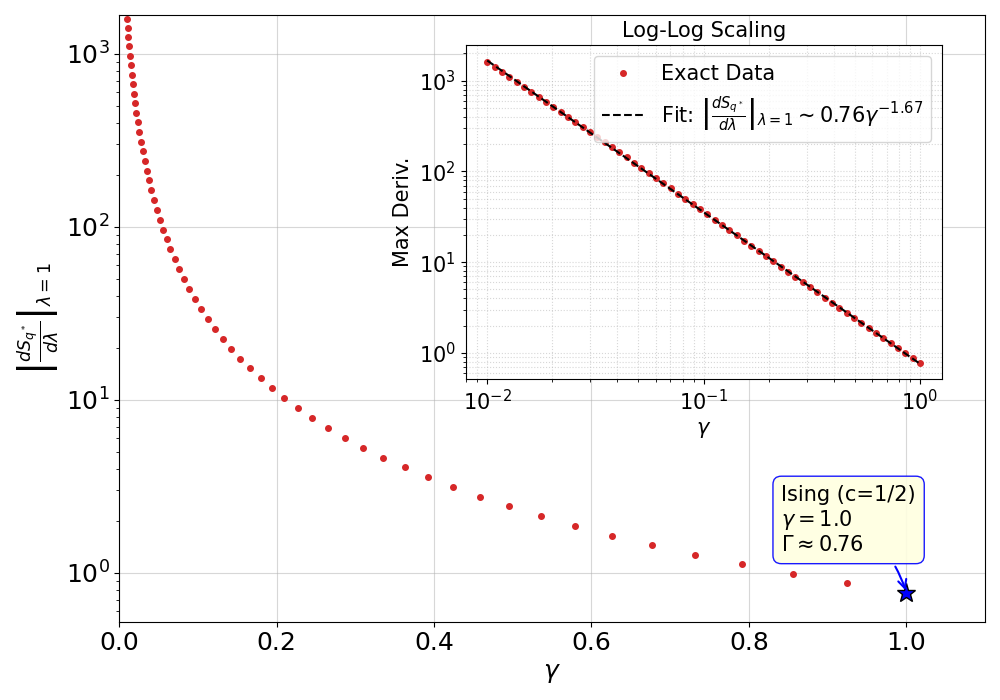}
\caption{Numerical estimate of $|\partial S_{q^{\ast}}/\partial\lambda|$ at $\lambda=1$ versus anisotropy $\gamma$, for $0.01\leq\gamma\leq1$. The derivative is evaluated using the interval $[1-h,1+h]$ with $h=10^{-6}$. Inset: the same data and a power-law fit $A_h\gamma^{-B_h}$ on logarithmic axes ($R^2\approx1$). The fit yields $A_h\approx0.7562\pm7\times10^{-4}$ and $B_h\approx1.6738\pm2\times10^{-4}$.}
\label{fig:XY_gamma}
\end{figure}

To test the $q$-generalized Gr\"uneisen response, we estimate $\partial S_q/\partial\lambda$ near $\lambda=1$ at the fixed Ising value $q=q^{\ast}=\sqrt{37}-6$ while varying $\gamma$. As shown in Fig.~\ref{fig:XY_gamma}, the estimated response increases approximately as a power law as $\gamma$ decreases. The numerical details are given in the figure caption.

For the symmetric numerical estimate $D_{q^{\ast}}(\gamma;h)=|S_{q^{\ast}}(1+h,\gamma)-S_{q^{\ast}}(1-h,\gamma)|/(2h)$, the fitted relation is
\begin{equation}
D_{q^{\ast}}(\gamma;h)\simeq A_h(q^{\ast})\gamma^{-B_h(q^{\ast})}.\label{gamma vs dSq}
\end{equation}
Here $A_h(q^{\ast})$ and $B_h(q^{\ast})$ are fit parameters at fixed $q^{\ast}$ and $h$. The relation indicates that, over the numerical range studied, the estimated derivative grows as a power law as the isotropic limit is approached. The fitted exponent $B_h(q^{\ast})$ characterizes this crossover from the Ising critical line toward the XX regime.

The fit concerns $\gamma>0$ at $\lambda=1$, where the critical theory remains in the Ising class. It therefore uses the same $q^{\ast}=\sqrt{37}-6$ throughout the plotted interval. At the separate zero-field XX point, the central charge is $c=1$ and the block-extensivity index changes to $\sqrt{10}-3$. Keeping these two limits distinct is necessary when interpreting the increase of the fitted response toward $\gamma=0$.

This result is consistent with the nonadditive regularization of the Gr\"uneisen parameter, and confirms that it is not a model-dependent artifact limited to the Ising chain. Instead, it proves that the relation between the central charge $c$ and the regularizing index $q^{\ast}$ constitutes a universal mechanism capable of suppressing mathematical divergences across different quantum critical phenomena, yielding informative and physically coherent thermodynamic quantities.

\subsection{From local concurrence to global block entropy}
To characterize the scaling behavior of quantum correlations, it is essential to investigate the local bipartite entanglement via the concurrence \cite{Wootters1998,Osterloh2002}. Given the ground state $|\psi\rangle$ and two spins $i$ and $j$ at distance $r=|i-j|$, the entanglement between them is encoded in the two-site reduced density matrix $\rho_{ij} =
\operatorname{Tr}_{\overline{ij}} |\psi\rangle\langle\psi|$, obtained by tracing out all the other spins of the chain. The concurrence is defined as
\begin{equation}
\mathcal{C}_r = \max\{0,\,\mu_1-\mu_2-\mu_3-\mu_4\}, \label{eq:concurrence}
\end{equation}
where $\mu_1\ge\mu_2\ge\mu_3\ge\mu_4$ are the square roots of the eigenvalues of $\hat{\rho}_{ij}\tilde{\rho}_{ij}$, and $\tilde{\rho}_{ij}=(\hat{\sigma}^y\otimes\hat{\sigma}^y)\,\hat{\rho}_{ij}^{*}\,(\hat{\sigma}^y\otimes\hat{\sigma}^y)$ is the spin-flipped state, the complex conjugation being taken in the $\hat{\sigma}^z$ basis. In the following, $\mathcal{C}_1$ denotes the concurrence between nearest neighbors.

The concurrence takes values in $[0,1]$: it vanishes for a separable pair and equals $1$ for a maximally entangled Bell pair. For two spin-$1/2$ particles, it is monotonically related to the entanglement of formation, $E_F=h\!\left(\tfrac{1+\sqrt{1-\mathcal{C}^2}}{2}\right)$, where $h(x)=-x\log_2x-(1-x)\log_2(1-x)$ \cite{Wootters1998}. Because $\hat\rho_{ij}$ is generally mixed, its von Neumann entropy also includes correlations with the rest of the chain; concurrence instead isolates bipartite entanglement within the pair. Squared concurrence also obeys the monogamy inequality of Coffman, Kundu, and Wootters \cite{Coffman2000}, which limits how entanglement can be shared among spins.

At $\lambda_c=1$, the correlation length diverges, but bipartite entanglement in the Ising chain remains confined to short ranges and vanishes beyond next-nearest neighbors \cite{Osborne_2002}. A key signature of the transition is the logarithmic singularity in the field derivative of $\mathcal C_1$ \cite{Osterloh2002}. The amplitude $A_C=\lim_{\lambda\to\lambda_c}\partial_\lambda\mathcal C_1/\ln|\lambda-\lambda_c|$ quantifies this local critical response; for the Ising case, $|A_C|=8/(3\pi^2)\simeq0.2702$ \cite{Osterloh2002}. Its sign depends on whether $\lambda$ is defined as $J/B$ or $B/J$.

Two-body measures cannot by themselves describe the macroscopic correlations of a critical ground state. For that purpose, we return to the block entanglement entropy. As shown in Ref.~\cite{caruso2008nonadditiveentropyreconcilesarea}, the Tsallis entropy grows asymptotically linearly with block size, $S_{q^{\ast}}(L)\sim s_{q^{\ast}}L$, at the Ising index $q^{\ast}=\sqrt{37}-6$. The coefficient $s_{q^{\ast}}=\lim_{L\to\infty}S_{q^{\ast}}(L)/L$ is a global entropic density that characterizes correlations between a macroscopic block and its environment.

The concurrence and block entropy therefore answer complementary questions. The former characterizes how entanglement is shared by a given pair of spins; the latter characterizes the information shared by a growing region with the rest of the chain. Comparing their critical amplitudes provides a way to test whether local and large-scale measures respond coherently as the anisotropy is changed.

The interplay between these local and global measures suggests a scaling relation. For $\gamma\in(0,1]$, the numerical results show that the entropic density grows approximately linearly with anisotropy, $s_{q^{\ast}}\propto\gamma$. This is consistent with the heuristic expectation $s_{q^{\ast}}\propto\xi_\gamma^{-1}$, where the crossover length $\xi_\gamma\sim\gamma^{-1}$ follows from the low-energy spectrum at $\lambda_c$, $\Lambda_k\simeq|k|\sqrt{k^2/4+\gamma^2}$. In the infrared regime $k\ll\gamma$, the dispersion becomes linear, $\Lambda_k\simeq v|k|$ with $v=\gamma$. We therefore expect the local concurrence-response amplitude to scale inversely with the excitation velocity, $|A_C|\propto v^{-1}\propto\gamma^{-1}$.

Combining these trends suggests an approximately invariant product, $s_{q^{\ast}}|A_C|\approx\mathrm{constant}$. A numerical fit of $s_{q^{\ast}}\propto|A_C|^{\eta}$ for $\gamma\in[0.05,1]$ gives $\eta\approx-0.966\pm0.013$, close to the expected value $-1$. The residual deviation may arise from finite-size effects at small $\gamma$, where $\xi_\gamma$ approaches the largest accessible block size. The inverse relation points to a connection between short-range bipartite entanglement and the correlations captured by the extensive block entropy. Its microscopic interpretation warrants further study.

This comparison is particularly informative near the isotropic limit. As $\gamma$ decreases, the scale over which the system resembles the XX chain grows, while the critical Ising velocity becomes small. The opposing trends of $s_{q^{\ast}}$ and $|A_C|$ summarize these changes in a compact form. The numerical agreement with an inverse law suggests a useful organizing principle for the crossover, even though the two observables describe different partitions of the same ground state.

\begin{figure}[htbp]
    \centering
    \includegraphics[width=\linewidth]{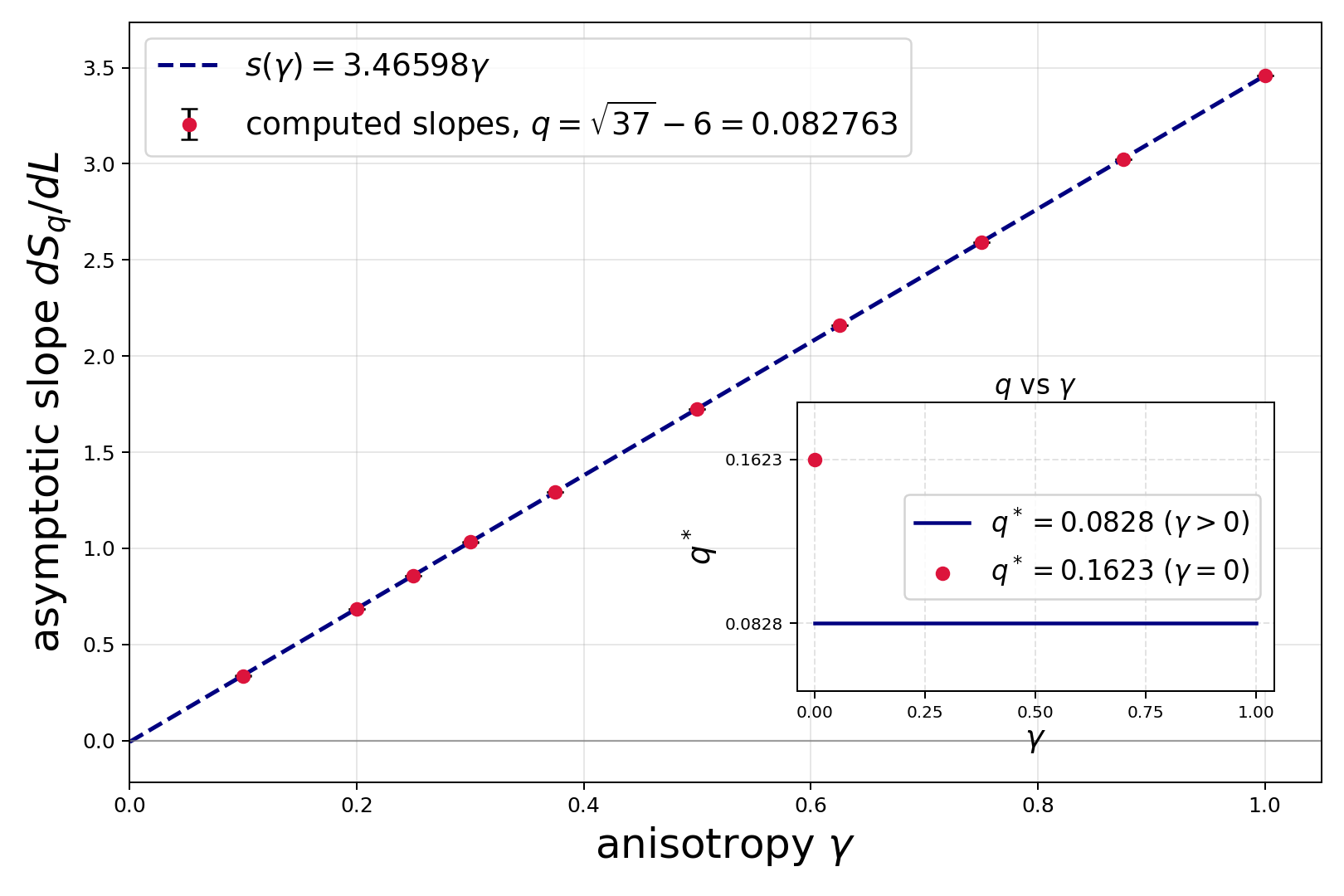}
    \caption{Entropic density $s_{q^{\ast}}$ versus anisotropy $\gamma$ for the critical XY chain. The data follow an approximately linear relation over the plotted range.}
    \label{s_q vs gamma}
\end{figure}

\begin{figure}[htbp]
    \centering
    \includegraphics[width=\linewidth]{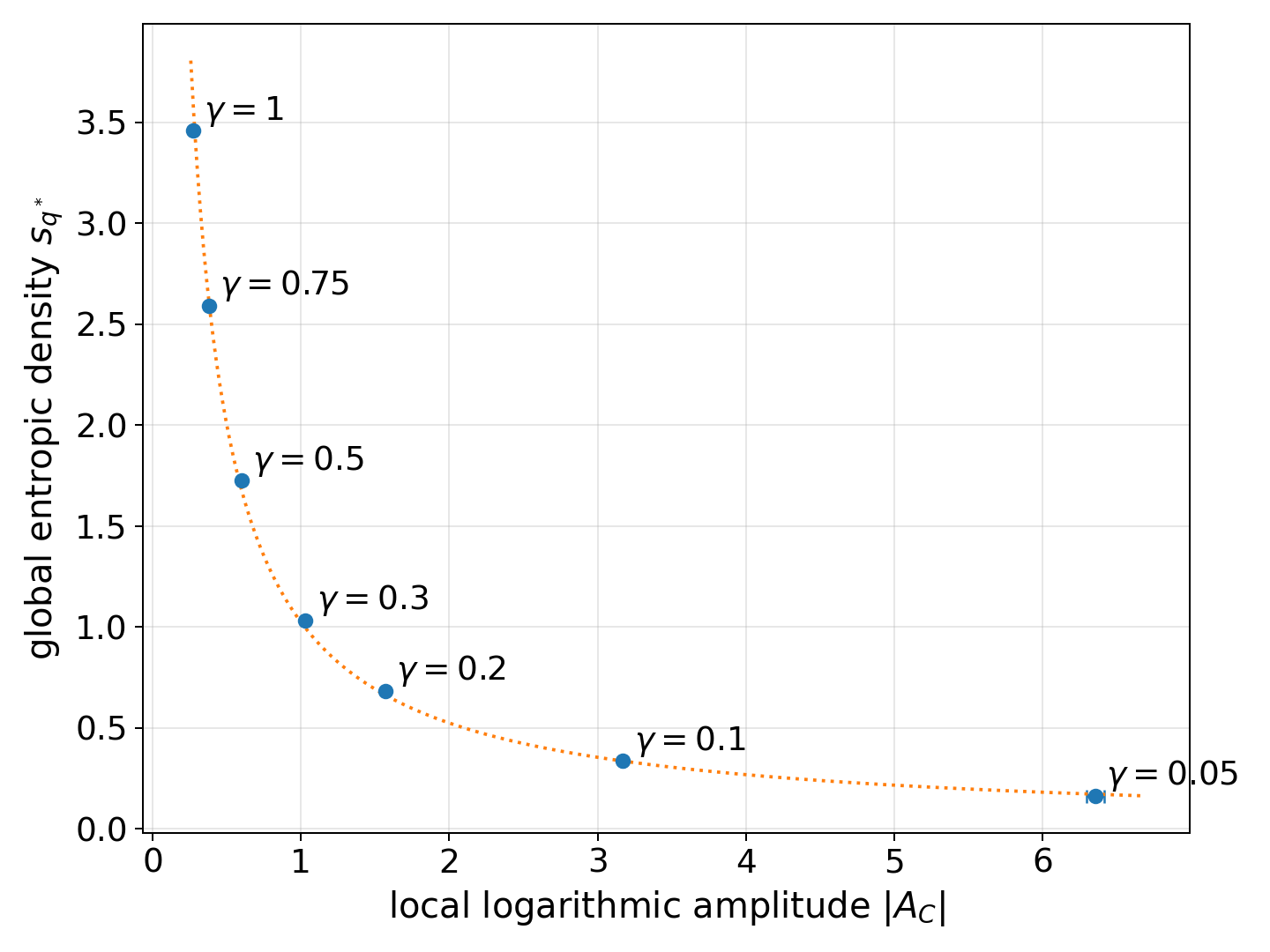}
    \caption{Local--global entanglement relation in the critical XY chain. The plot shows the global entropic density $s_{q^{\ast}}$ as a function of the magnitude of the local logarithmic concurrence amplitude $|A_C|$ for $\gamma\in[0.05,1]$. The dotted trend line shows the approximate inverse relation $s_{q^{\ast}}|A_C|\approx\mathrm{constant}$, connecting the local and global critical scaling amplitudes.}
    \label{s_qstar_vs_concurrence_amplitude}
\end{figure}

\section{Conclusions}\label{conclusions}

We have investigated a generalized Gr\"uneisen response at quantum criticality
within the framework of nonadditive statistical mechanics. By using the entropy
$S_q$ and selecting the index $q=q^{\ast}$ from the extensivity of block entropy,
we find a finite generalized response at the critical point.

Starting from the transverse-field Ising chain, we extended the analysis to the
anisotropic XY model. For $0<\gamma\leq1$, the same qualitative behavior is found:
the critical response is suppressed at $q^{\ast}=\sqrt{37}-6$, the value selected
by the block-extensivity criterion for the Ising universality class. In the
zero-field XX chain, the central charge changes to $c=1$ and the corresponding
block-extensivity index becomes $q^{\ast}=\sqrt{10}-3$. As $\gamma$ approaches zero
along the Ising critical line, the numerical response grows as a power law,
revealing a crossover toward the XX regime.

These results support the proposed nonadditive regularization of critical
responses beyond the Ising chain. They suggest that the entropic index selected
by block extensivity also carries information about local critical behavior.
The relation between the two provides a possible route to a unified description
of quantum criticality within nonadditive statistical mechanics.

The anisotropy dependence adds a further test of this interpretation. The same
Ising value of $q^{\ast}$ applies along the critical line for $\gamma>0$, yet the
amplitude of the response changes markedly as the XX limit is approached. The
power-law fit makes this change quantitative, while the distinct index of the
zero-field XX chain identifies the change of universality class. Together, these
results give the proposed mechanism a broader setting than the Ising benchmark
alone.

Extending this analysis to other many-body systems, higher dimensions, and
nonequilibrium critical phenomena is a natural direction for future work. The
observed relation between the block-entropic density and the concurrence-response
amplitude also suggests a way to compare local and global correlations across
critical spin chains.

\begin{acknowledgments}
C. T. acknowledges partial financial support from the Brazilian Agencies CNPq and FAPERJ. L.N. acknowledges G.N.N.Angilella for his stimulating comments and suggestions.
\end{acknowledgments}

\bibliography{bibliography}

@article{Soares2025,
  title = {Universally nondiverging {Grüneisen} parameter at critical points},
  author = {Soares, Samuel M. and Squillante, Lucas and Lima, Henrique S. and Tsallis, Constantino and de Souza, Mariano},
  journal = {Phys. Rev. B},
  volume = {111},
  issue = {6},
  pages = {L060409},
  numpages = {5},
  year = {2025},
  month = {Feb},
  publisher = {American Physical Society},
  doi = {10.1103/PhysRevB.111.L060409}
}

@article{Soaresetal2026,
	doi = {10.1088/1402-4896/ae90fd},
	url = {https://dx.doi.org/10.1088/1402-4896/ad3b2e},
	year = {2026},
	month = {aug},
	publisher = {IOP Publishing},
	volume = {101},
	number = {32},
	pages = {325201},
	author = {Samuel M Soares and Lucas Squillante and Henrique S Lima and Constantino Tsallis and Mariano de Souza},
	title = {Universal and non-universal facets of quantum critical phenomena unveiled along the Schmidt decomposition theorem},
	journal = {Physica Scripta}
}

@book{sachdev2023quantum,
  title={Quantum Phases of Matter},
  author={Sachdev, Subir},
  edition={1st},
  year={2023},
  publisher={Cambridge University Press},
  address={Cambridge},
  doi={https://doi.org/10.1017/9781009212717}
}

@article{Osborne_2002,
   title={Entanglement in a simple quantum phase transition},
   volume={66},
   ISSN={1094-1622},
   url={http://dx.doi.org/10.1103/PhysRevA.66.032110},
   DOI={10.1103/physreva.66.032110},
   number={3},
   journal={Physical Review A},
   publisher={American Physical Society (APS)},
   author={Osborne, Tobias J. and Nielsen, Michael A.},
   year={2002},
   month=sep }

@article{Tsallis1988,
  title = {Possible generalization of {Boltzmann-Gibbs} statistics},
  author = {Tsallis, Constantino},
  journal = {J. Stat. Phys.},
  volume = {52},
  pages = {479--487},
  year = {1988},
  publisher = {Springer},
  doi = {10.1007/BF01016429}
}

@article{TsallisChaos2025,
    author = {Tsallis, Constantino},
    title = {On the mathematical divergences emerging in the theory of critical phenomena within Boltzmann-Gibbs statistical mechanics},
    journal = {Chaos: An Interdisciplinary Journal of Nonlinear Science},
    volume = {35},
    number = {10},
    pages = {103131},
    year = {2025},
    month = {10},
    ISSN = {1054-1500},
    doi = {10.1063/5.0290907},
    url = {https://doi.org/10.1063/5.0290907},
}

@article{Osterloh2002,
  title = {Scaling of entanglement close to a quantum phase transition},
  author = {Osterloh, A. and Amico, L. and Falci, G. and Fazio, R.},
  journal = {Nature},
  volume = {416},
  pages = {608--615},
  year = {2002},
  publisher = {Nature Publishing Group},
  doi = {10.1038/416608a}
}

@article{Vidal2003,
  title = {Entanglement in Quantum Critical Phenomena},
  author = {Vidal, G. and Latorre, J. I. and Rico, E. and Kitaev, A.},
  journal = {Phys. Rev. Lett.},
  volume = {90},
  issue = {22},
  pages = {227902},
  year = {2003},
  month = {Jun},
  publisher = {American Physical Society},
  doi = {10.1103/PhysRevLett.90.227902}
}

@article{Pasquale_Calabrese_2004,
   title={Entanglement entropy and quantum field theory},
   volume={2004},
   ISSN={1742-5468},
   url={http://dx.doi.org/10.1088/1742-5468/2004/06/P06002},
   DOI={10.1088/1742-5468/2004/06/p06002},
   number={06},
   journal={Journal of Statistical Mechanics: Theory and Experiment},
   publisher={IOP Publishing},
   author={Pasquale Calabrese and John Cardy},
   year={2004},
   month=june, pages={P06002} }

@article{Its2005,
  title = {Entanglement in the XY spin chain},
  author = {Its, A. R. and Jin, B.-Q. and Korepin, V. E.},
  journal = {J. Phys. A: Math. Gen.},
  volume = {38},
  number = {13},
  pages = {2975},
  year = {2005},
  publisher = {IOP Publishing},
  doi = {10.1088/0305-4470/38/13/001}
}

@article{Latorre2004,
  title = {Ground state entanglement in quantum spin chains},
  author = {Latorre, J. I. and Rico, E. and Vidal, G.},
  journal = {Quant. Inf. Comput.},
  volume = {4},
  number = {1},
  pages = {48--92},
  year = {2004},
  publisher = {Rinton Press}
}

@article{Squillante_2023,
   title={Grüneisen parameter as an entanglement compass and the breakdown of the Hellmann-Feynman theorem},
   volume={108},
   ISSN={2469-9969},
   url={http://dx.doi.org/10.1103/PhysRevB.108.L140403},
   DOI={10.1103/physrevb.108.l140403},
   number={14},
   journal={Physical Review B},
   publisher={American Physical Society (APS)},
   author={Squillante, Lucas and Ricco, Luciano S. and Ukpong, Aniekan Magnus and Lagos-Monaco, Roberto E. and Seridonio, Antonio C. and de Souza, Mariano},
   year={2023},
   month=oct }

@article{Tsallis_2026,
doi = {10.1209/0295-5075/ae4d01},
url = {https://doi.org/10.1209/0295-5075/ae4d01},
year = {2026},
month = {mar},
publisher = {EDP Sciences, IOP Publishing and Società Italiana di Fisica},
volume = {153},
number = {6},
pages = {61001},
author = {Tsallis, Constantino},
title = {Area law: Canonical and microcanonical thermostatistics grounded on nonadditive entropies},
journal = {Europhysics Letters},
}

@article{Wootters1998,
  author  = {Wootters, William K.},
  title   = {Entanglement of Formation of an Arbitrary State of Two Qubits},
  journal = {Phys. Rev. Lett.}, volume = {80}, pages = {2245}, year = {1998},
  doi     = {10.1103/PhysRevLett.80.2245}}

@article{Coffman2000,
  author  = {Coffman, Valerie and Kundu, Joydip and Wootters, William K.},
  title   = {Distributed entanglement},
  journal = {Phys. Rev. A}, volume = {61}, pages = {052306}, year = {2000},
  doi     = {10.1103/PhysRevA.61.052306}}

@article{PhysRevA.75.052329,
  title = {Entanglement entropy in random quantum spin-$S$ chains},
  author = {Saguia, A. and Sarandy, M. S. and Boechat, B. and Continentino, M. A.},
  journal = {Phys. Rev. A},
  volume = {75},
  issue = {5},
  pages = {052329},
  numpages = {4},
  year = {2007},
  month = {May},
  publisher = {American Physical Society},
  doi = {10.1103/PhysRevA.75.052329},
  url = {https://link.aps.org/doi/10.1103/PhysRevA.75.052329}
}

@article{Saguia_2010,
   title={Nonadditive entropy for random quantum spin-S chains},
   volume={374},
   ISSN={0375-9601},
   url={http://dx.doi.org/10.1016/j.physleta.2010.06.038},
   DOI={10.1016/j.physleta.2010.06.038},
   number={34},
   journal={Physics Letters A},
   publisher={Elsevier BV},
   author={Saguia, A. and Sarandy, M.S.},
   year={2010},
   month=July, pages={3384–3388} }

@article{caruso2008nonadditiveentropyreconcilesarea,
      title={Nonadditive entropy reconciles the area law in quantum systems with classical thermodynamics}, 
      author={Filippo Caruso and Constantino Tsallis},
      journal={Physical Review E},
      volume={78},
      number={2},
      pages={021102},
      year={2008},
      publisher={American Physical Society},
      doi={10.1103/PhysRevE.78.021102},
      url={https://link.aps.org/doi/10.1103/PhysRevE.78.021102}
}

@article{lieb1961two,
  title   = {Two soluble models of an antiferromagnetic chain},
  author  = {Lieb, Elliott and Schultz, Theodore and Mattis, Daniel},
  journal = {Annals of Physics},
  volume  = {16},
  number  = {3},
  pages   = {407--466},
  year    = {1961},
  doi     = {10.1016/0003-4916(61)90115-4},
  url     = {https://www.math.ucdavis.edu/~bxn/lieb1961.pdf}
}

@article{barouch1971statistical,
  title   = {Statistical Mechanics of the {XY} Model. {II}. Spin-Correlation Functions},
  author  = {Barouch, Eytan and McCoy, Barry M.},
  journal = {Physical Review A},
  volume  = {3},
  number  = {2},
  pages   = {786--804},
  year    = {1971},
  doi     = {10.1103/PhysRevA.3.786},
  url     = {https://link.aps.org/pdf/10.1103/PhysRevA.3.786}
}

@article{amico2008entanglement,
  title   = {Entanglement in many-body systems},
  author  = {Amico, Luigi and Fazio, Rosario and Osterloh, Andreas and Vedral, Vlatko},
  journal = {Reviews of Modern Physics},
  volume  = {80},
  number  = {2},
  pages   = {517--576},
  year    = {2008},
  doi     = {10.1103/RevModPhys.80.517},
  url     = {https://link.aps.org/doi/10.1103/RevModPhys.80.517}
}

@article{calabrese2005evolution,
  title   = {Evolution of entanglement entropy in one-dimensional systems},
  author  = {Calabrese, Pasquale and Cardy, John},
  journal = {Journal of Statistical Mechanics: Theory and Experiment},
  volume  = {2005},
  number  = {04},
  pages   = {P04010},
  year    = {2005},
  doi     = {10.1088/1742-5468/2005/04/P04010},
  url     = {https://arxiv.org/abs/cond-mat/0503393}
}

@article{latorre2004groundstateentanglementquantum,
      title={Ground state entanglement in quantum spin chains}, 
      author={J. I. Latorre and E. Rico and G. Vidal},
      journal={Quantum Information and Computation},
      volume={4},
      number={1},
      pages={48--92},
      year={2004},
      publisher={Rinton Press},
      doi={10.26421/QIC4.1-4},
      url={https://www.rintonpress.com/journals/doi/QIC4.1-4.html}
}

\end{document}